\documentclass[journal,10pt]{IEEEtran}
\IEEEoverridecommandlockouts
\usepackage[
    style=ieee,
    maxnames=3,
    maxbibnames=3
]{biblatex}
\usepackage{amsmath,amssymb,amsfonts}
\usepackage{booktabs}
\usepackage{array}
\usepackage{mathtools}
\usepackage{graphicx}
\usepackage{textcomp}
\usepackage{xcolor}
\usepackage{adjustbox}
\usepackage{tikz}
\usepackage{pgfplots}
\usetikzlibrary{positioning, arrows.meta, calc, shapes.geometric, fit, backgrounds}
\usepackage{enumitem}
\usepackage{caption}
\DeclareUnicodeCharacter{0308}{ }
\usepackage[left=0.60in,right=0.65in,top=0.75in,bottom=1.05in]{geometry}
\usepackage[T1]{fontenc}
\usepackage{amsthm, bm, siunitx}

\DeclareSourcemap{\maps[datatype=bibtex]{\map{
  \step[fieldsource=journal, match=\regexp{IEEE\s+Communications\s+Magazine}, replace={IEEE Commun. Mag.}]
  \step[fieldsource=journal, match=\regexp{IEEE\s+Transactions\s+on\s+Wireless\s+Communications}, replace={IEEE Trans. Wireless Commun.}]
  \step[fieldsource=journal, match=\regexp{IEEE\s+Journal\s+on\s+Communications\s+and\s+Sensing\s+\(JC.+S\)}, replace={IEEE J. Commun. Sens.}]
  \step[fieldsource=journal, match=\regexp{Computer\s+Networks}, replace={Comput. Netw.}]
  \step[fieldsource=booktitle, match=\regexp{IEEE\s+Symposium\s+on\s+Joint\s+Communications\s+and\s+Sensing\s+\(JC.+S\),\s+Demo\s+Track}, replace={Proc. IEEE Symp. Joint Commun. Sens., Demo Track}]
  \step[fieldsource=booktitle, match=\regexp{Proc\.\s+ACM\s+Workshop\s+on\s+Hot\s+Topics\s+in\s+Networks\s+\(HotNets\)}, replace={Proc. ACM HotNets}]
  \step[fieldsource=booktitle, match=\regexp{Findings\s+of\s+the\s+Association\s+for\s+Computational\s+Linguistics\s+\(ACL\)}, replace={Findings of ACL}]
}}}
\AtEveryBibitem{\clearfield{doi}\clearfield{url}\clearfield{isbn}}
\DeclareFieldFormat{sentencecase}{#1}

\graphicspath{{figures/}}

\definecolor{TUMBlue}{rgb}{0.000,0.396,0.741}
\definecolor{TUMDarkerBlue}{rgb}{0.000,0.322,0.576}
\definecolor{TUMGreen}{RGB}{162,173,0}
\definecolor{TUMOrange}{RGB}{227,114,34}
\definecolor{TUMDarkGray}{rgb}{0.2,0.2,0.2}
\definecolor{TUMLightGray}{rgb}{0.8,0.8,0.8}
\colorlet{skPredict}{TUMBlue}
\colorlet{skReconcile}{TUMGreen!72!black}
\colorlet{skDirect}{TUMOrange}
\colorlet{stdC}{TUMDarkerBlue}
\colorlet{compC}{TUMGreen!72!black}

\makeatletter
\def\section{\@startsection{section}{1}{\z@}{1.5ex plus 0.5ex minus 0.5ex}%
{0.7ex plus 0.5ex minus 0ex}{\normalfont\normalsize\centering\scshape}}
\def\subsection{\@startsection{subsection}{2}{\z@}{1.5ex plus 0.5ex minus 0.5ex}%
{0.7ex plus 0.5ex minus 0ex}{\normalfont\normalsize\itshape}}
\makeatother
\AtBeginDocument{\setlength{\abovecaptionskip}{0.25\baselineskip}}
\pgfplotsset{compat=1.18}

\definecolor{figdark}{rgb}{0.345,0.345,0.353}   %
\definecolor{figgray}{rgb}{0.612,0.616,0.624}   %
\definecolor{figlight}{rgb}{0.851,0.855,0.859}  %
\definecolor{dirOracle}{HTML}{007C30}           %
\definecolor{dirOther}{HTML}{98C6EA}            %
\definecolor{dirOptimistic}{HTML}{003359}       %
\definecolor{dirWall}{HTML}{9C2A85}             %
\definecolor{dirDoor}{HTML}{F2C14E}             %
\definecolor{errA}{HTML}{003359}
\definecolor{errB}{HTML}{64A0C8}
\definecolor{errC}{HTML}{F2F2F2}
\definecolor{errD}{HTML}{E37222}
\definecolor{errE}{HTML}{B1561A}

\tikzset{
  fig/.style={font=\scriptsize},
  figtitle/.style={font=\scriptsize\bfseries},
  figmuted/.style={font=\scriptsize, text=figdark},
  figarrow/.style={-{Latex[length=1.6mm]}, line width=0.7pt},
}
\pgfplotsset{
  paperaxis/.style={
    font=\scriptsize,
    tick label style={font=\scriptsize},
    label style={font=\scriptsize},
    axis line style={line width=0.4pt},
    tick style={line width=0.4pt, black},
    major tick length=2pt,
    grid style={line width=0.3pt, figlight},
    scale only axis,
    clip=false,
  },
}

\def\DirectXmin{-9.64}
\def\DirectXmax{2.06}
\def\DirectYmin{-4.57}
\def\DirectYmax{4.03}
\def\DirectBSX{-5.52}
\def\DirectBSY{1.76}
\def\DirectBSShiftX{4.0pt}
\def\DirectBSShiftY{-0.2pt}
\def\DirectBSAnchor{west}
\def\DirectStartX{1.00}
\def\DirectStartY{3.00}
\def\DirectStartShiftX{3.9pt}
\def\DirectStartShiftY{1.1pt}
\def\DirectStartAnchor{west}
\def\DirectGoalX{-8.60}
\def\DirectGoalY{-3.50}
\def\DirectGoalShiftX{-2.1pt}
\def\DirectGoalShiftY{-3.4pt}
\def\DirectGoalAnchor{north east}
\def\DirectG{-64.7}
\def\DirectAgentRoom{-69.1}
\def\DirectAgentVerdict{misses}
\def\DirectOracleRoom{-64.5}
\def\DirectOracleVerdict{meets}
\def\DirectWallKey{Wall: twin plasterboard, room concrete}
\def\DirectDoorKey{Doors: twin metal, room wood}
\def\DirectEpisodes{70}
\def\DirectOptimisticEpisodes{30}
\def\DirectOtherEpisodes{40}

\newcommand{\Predict}{\textsc{Predict}}
\newcommand{\Reconcile}{\textsc{Reconcile}}
\newcommand{\Direct}{\textsc{Direct}}

\begin{document}

\title{Predict, Reconcile, Direct: Three Skills for Digital-Twin Enabled Agentic 6G Base Stations
\thanks{Supported in part by the BMFTR under Grants 16KISK002 and 16KIS2414 (6G-life), 16KISS013 (CommUnity),
16KIS2462 (AISAC), 16KISQ077 (QD-CamNetz), and 16KIS1598K (QuaPhySI) and through 6G-Atlantic Bridges (LTI TUM--Princeton),
by the Bavarian Ministries of Science and the Arts (GAIn) and of Economic Affairs (6G Future Lab Bavaria),
and by the DFG under Project IDs 565653523 (SPP~2378) and 390696704 (EXC~2050/2, CeTI).}
}

\author{%
\IEEEauthorblockN{%
Vlad~C.~Andrei\IEEEauthorrefmark{1},
Aladin~Djuhera\IEEEauthorrefmark{1},
Xinyang~Li\IEEEauthorrefmark{1},
Amin~Seffo\IEEEauthorrefmark{1},
Ullrich~J.~M{\"o}nich\IEEEauthorrefmark{1},
Holger~Boche\IEEEauthorrefmark{1}}\\
\IEEEauthorblockA{\IEEEauthorrefmark{1}Technical University of Munich, Munich, Germany\\
Email: \{vlad.andrei, aladin.djuhera, xinyang.li, amin.seffo, moenich, boche\}@tum.de}
}

\maketitle

\begin{abstract}
Mobile network standardization fixes technologies and use cases a decade before the market can respond.
Millimeter wave and URLLC show the result, since both were standardized and built, but not adopted by the industries
they targeted.
Integrated Sensing and Communications, site-specific Digital Twins, and agentic AI now allow a different process, in
which the standard fixes a compact base and everything above it stays adaptable.
We show how.
We model the Base Station as an agent that acts over a wireless-native Digital Twin of its site through three skills,
written in plain text over standardized tools.
\Predict{} reads the twin, \Reconcile{} finds where it disagrees with reality, and \Direct{} acts on it.
Standardization then covers the PHY, the MAC, the tool interfaces, and the security guarantees, and new capabilities
ship as skills instead of releases.
We validate the concept in simulation and on a hardware testbed in FR3, the band of future 6G base stations.
The agentic base station is possible today, but bringing it to scale takes the whole community.
\end{abstract}


\section{Introduction}
Mobile network standardization has failed the markets it serves, and two pillars of 5G show it.
Millimeter-wave deployment lagged its forecasts because its economics never closed under its capital
expense~\cite{gsma2021mmwave}.
Ultra-Reliable Low-Latency Communications (URLLC) never took hold in the manufacturing settings it was built
for, again because of its cost and of requirements those industries did not need~\cite{urllc2024hotnets}.
The cause is structural.
Standardization fixes a technology and a set of loosely defined use cases over a ten-year cycle,
and thereby freezes the market a decade ahead.
This served an era when communications had a well-defined role and markets moved slowly.
A frozen market rarely adopts what it is handed.

Since work on 6G began around 2019, three enablers have matured.
Integrated Sensing and Communications (ISAC) turns the radio interface into a multimodal sensor, as validated on
testbeds~\cite{andrei2024dtplatform, andrei2025multimodal, ji2023isactestbed}.
Site-specific Digital Twins (DTs) drive simulation, prediction, and decision feedback at the channel
level~\cite{alkhateeb2023rtdt, hoydis2024sionnart}.
Agentic AI plans and calls tools, in wireless and
beyond~\cite{agentran2025,agoran2025,djuhera2026monolithic}.
Together, they allow the standardization process itself to change in an economically viable way.

The literature holds these pieces but does not connect them.
RAN agents reason over logs and KPIs, not the physics of the
site~\cite{agentran2025,agoran2025}.
DTs are rarely calibrated against measurements and mostly train other networks~\cite{sitebeam2025}, under a
seldom quantified shift between simulation and reality~\cite{andrei2025multimodal}.
They are seldom used to act and almost never connected to the agents orchestrating the network, and no framework uses
the
sensing information of ISAC~\cite{keskin2025isac}.
Our three contributions bridge these gaps.
\begin{enumerate}[leftmargin=*, nosep]
  \item A vision of the Base Station (BS) as an agent over a wireless-native DT, inverting
  the standardization burden.
  \item The minimum set of capabilities that such an agent needs, namely the skills \Predict, \Reconcile, and
  \Direct, written in plain text over a standardized tool layer.
  \item An evaluation on hardware in FR3, the workhorse band of 6G, where the twin and \Predict{} are
  scored against measurements at 9\,GHz, and \Reconcile{} and \Direct{} against a simulated ground truth with injected
  faults.
\end{enumerate}

\section{The Agentic Base Station}
\begin{figure}[!t]
\centering
\input{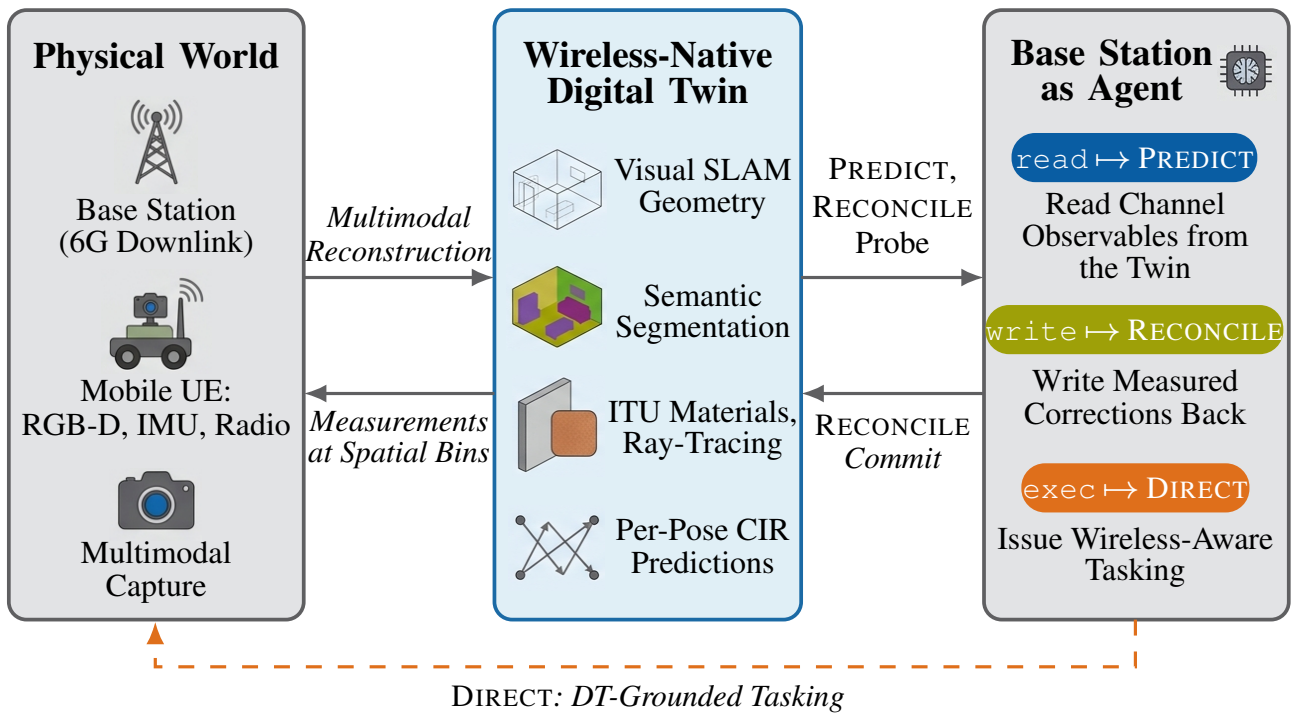}
\caption{The agentic BS builds a wireless-native twin of its
environment~\cite{andrei2024dtplatform,andrei2025multimodal} and acts over it through three skills.
}
\label{fig:concept}
\end{figure}

\begin{figure}[!t]
\centering
\begin{tikzpicture}[
  x=\columnwidth, y=1cm, fig,
  panel/.style={draw, rounded corners=2.5pt, align=left, inner sep=3pt, line width=0.7pt,
                text width=\dimexpr0.475\columnwidth-6.7pt\relax},
  cad/.style={figtitle, align=center}
]
\node[panel, fill=TUMGreen!14, draw=TUMGreen, anchor=north west] (comp) at (0.525,0) {%
  {\bfseries Proposed: Composable Skills}\\[1pt]
  {\itshape\color{black!55} Continuous Skill Cadence}\\[3pt]
  $\bullet$~\Predict, \Reconcile, \Direct\\
  $\bullet$~Mission Policies and Planners%
};
\node[panel, fill=TUMBlue!8, draw=TUMBlue, anchor=north, below=0.55cm of comp] (base) {%
  {\bfseries Proposed: Standardized Base}\\[1pt]
  {\itshape\color{black!55} Compact, Stable Substrate}\\[3pt]
  $\bullet$~PHY, MAC\\
  $\bullet$~Beam Management, Mobility\\
  $\bullet$~\textbf{Agent--Tool Interfaces}\\
  $\bullet$~\textbf{Security, Privacy, Resilience}\\
  $\bullet$~Interoperability Primitives%
};
\draw[figarrow, TUMGreen!60!black] (comp.south) -- (base.north)
  node[midway, right=3pt, font=\scriptsize\itshape, text=black] {Composes On};
\node[cad, text=TUMBlue, anchor=north, below=1.5mm of base.south] (rcap)
  {$\approx$ A Generation's Worth Every Year};
\node[panel, draw=none, anchor=north west] (today) at (0,0) {%
  {\bfseries Today: Monolithic Specification}\\[1pt]
  {\itshape\color{black!55} All Standardized as One Block}\\[3pt]
  $\bullet$~PHY: Waveform, Numerology, FEC\\
  $\bullet$~MAC: HARQ, Scheduling, RACH\\
  $\bullet$~RLC, PDCP, RRC, NAS\\
  $\bullet$~Beam Management\\
  $\bullet$~Mobility, Handover\\
  $\bullet$~Service-Based Architecture\\
  $\bullet$~Network Slicing, QoS\\
  $\bullet$~O-RAN Interfaces\\
  $\bullet$~NWDAF Analytics\\
  $\bullet$~Use Cases (eMBB, URLLC, mMTC)%
};
\begin{scope}[on background layer]
  \path[fill=TUMOrange!8, draw=TUMOrange, rounded corners=2.5pt, line width=0.7pt]
    (today.north west) rectangle (today.east |- base.south);
\end{scope}
\node[cad, text=TUMOrange, anchor=north] at (today.south |- rcap.north)
  {$\approx$ One Generation Every Ten Years};
\end{tikzpicture}
\caption{One monolithic specification on a ten-year cycle gives way to a compact standardized base on which skills
compose.}
\label{fig:standardization}
\end{figure}
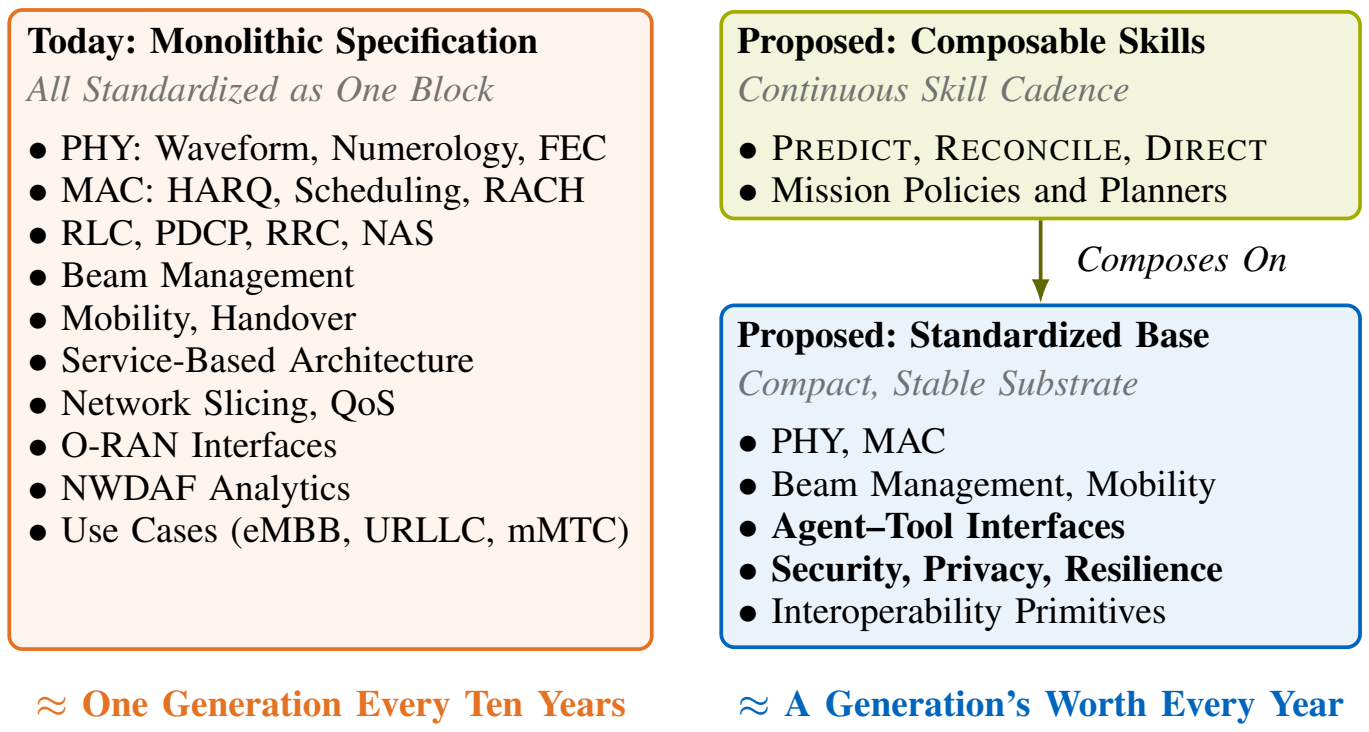

The agentic BS serves a 5G or 6G downlink (Fig.~\ref{fig:concept}) and captures multimodal
data, namely RGB-D, IMU, and radio sensing, from its own sensors or from those of its users.
From these data it builds a DT of its environment using visual SLAM, segmentation, and spatial AI, and connects it to
a ray tracer~\cite{hoydis2024sionnart} to obtain a digital replica of the wireless world.
Capture, reconstruction, and ray tracing are the primitives of the concept, since they determine how information is
collected and processed.
Standardized tools build on them, for example one that simulates the link at a position, or one that compares the
twin with a measurement.
Tools form the basis of skills, such as finding the best link, and skills compose into use cases, such as guiding a
robot along a route with coverage.
The language model only decides which tool to call and with which arguments, so that every number it reports is
computed by the ray tracer or measured by the radio, and none by the model.
The agent runs on the slow loop, from seconds to minutes, and leaves the real-time PHY and MAC untouched.

To be credible, the agent must be functional at the primitive level, and the primitives of any agent
reduce to three, namely \emph{read}, \emph{write}, and \emph{bash}, as in a Unix shell, on which coding agents are
built as well.
An agent that cannot read the twin cannot check a decision against physics, one that cannot write it cannot follow a
changing environment, and one that cannot execute cannot turn a decision into an effect on the link.
Three skills realize these primitives and are the minimum for the concept to work.
\emph{\Predict} reads the twin, that is, the channel observables it simulates, the poses, and the scene, which turns
site-specific link prediction~\cite{sitebeam2025} into a primitive that any policy can invoke.
\emph{\Reconcile} writes the twin, where its diagnose half detects a discrepancy between simulation and measurement,
localizes it, and names a cause, and its commit half writes the correction back.
\emph{\Direct} executes, that is, it issues tasks in the real world based on what the BS can simulate and reconcile,
for example optimizing a power allocation or a schedule, or instructing a user to move to better connectivity, as in
\textsc{SCoTT}~\cite{djuhera2025scott}.

The main consequence is that the concept inverts the standardization burden
(Fig.~\ref{fig:standardization}).
Today, one monolithic specification standardizes everything from the PHY and MAC through the RAN to the use cases.
In its place we propose a compact and stable base, which holds only the PHY and MAC, the agent-tool interfaces,
the interoperability primitives, and the security, privacy, and resilience functions.
Skills compose on this base and enable all use cases on the same hardware and infrastructure, in line with
the case for composable intelligence~\cite{djuhera2026monolithic}.
The complexity of a use case thereby moves into a skill, which is a Markdown file, so that the standard fixes the
substrate and not the application, and no longer freezes the market.
A generation's worth of capability can then ship every year, and for some use cases every month.
Security, privacy, and resilience belong in the base because an agent that acts through tools inherits the attack
surface of its model, for which indirect prompt injection and tool-protocol exploits are already
documented~\cite{zhan2024injecagent}.

\section{System Implementation}
\begin{figure*}[!t]
\centering
\setlength{\tabcolsep}{3pt}
\newlength{\twinrow}\setlength{\twinrow}{\dimexpr0.75\textwidth-18pt\relax}
\begin{tabular}{@{}cccc@{}}
\includegraphics[width=0.1974\twinrow]{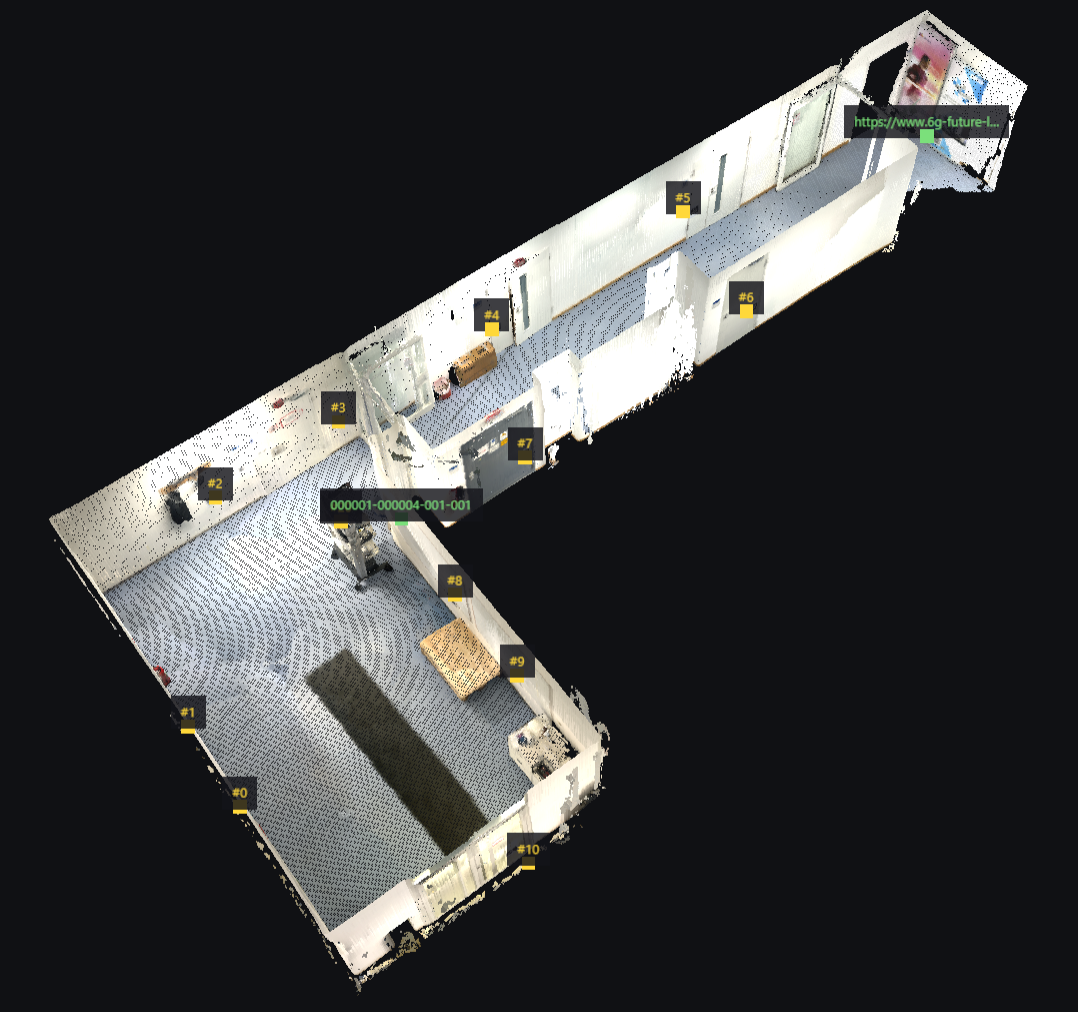} &
\includegraphics[width=0.2057\twinrow]{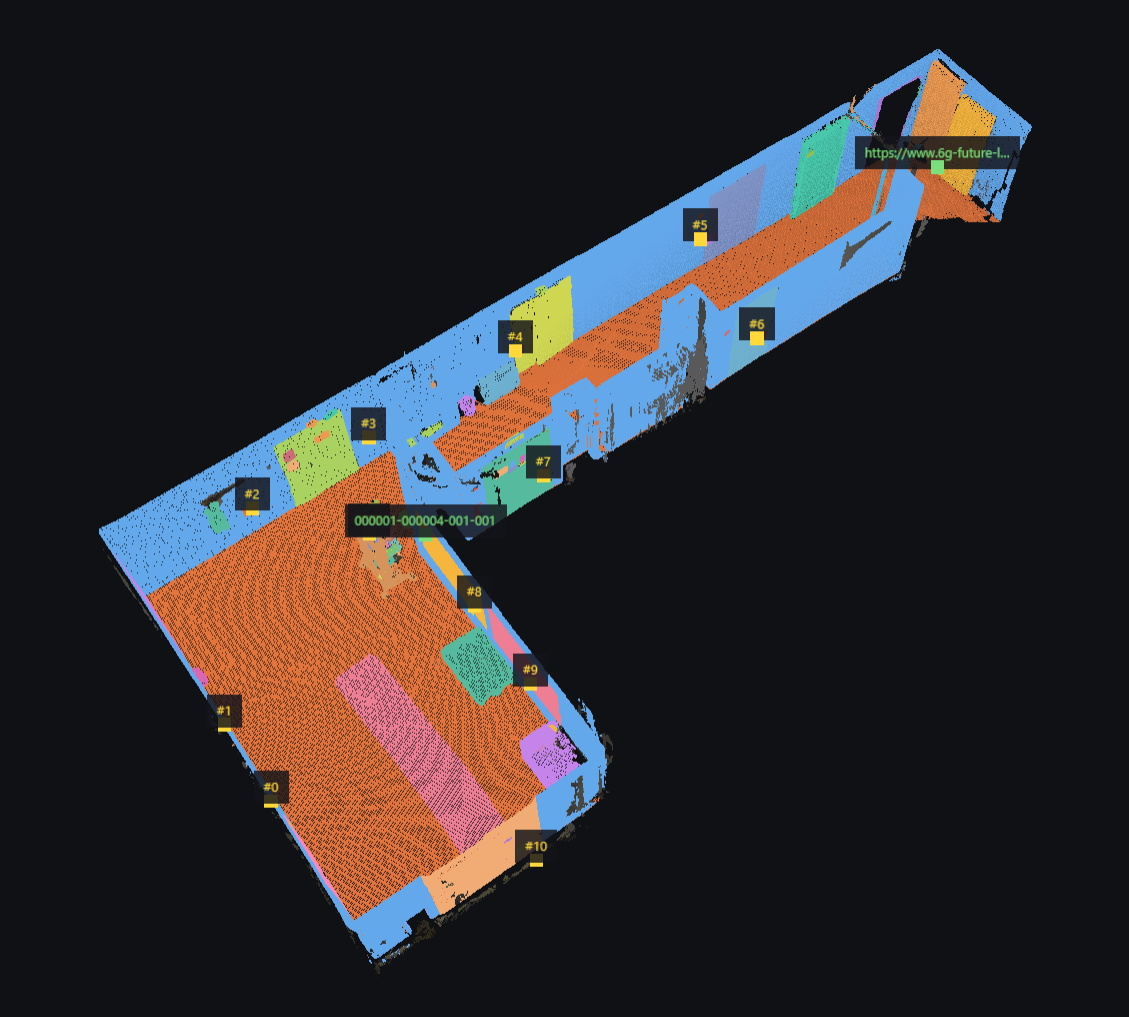} &
\includegraphics[width=0.2232\twinrow]{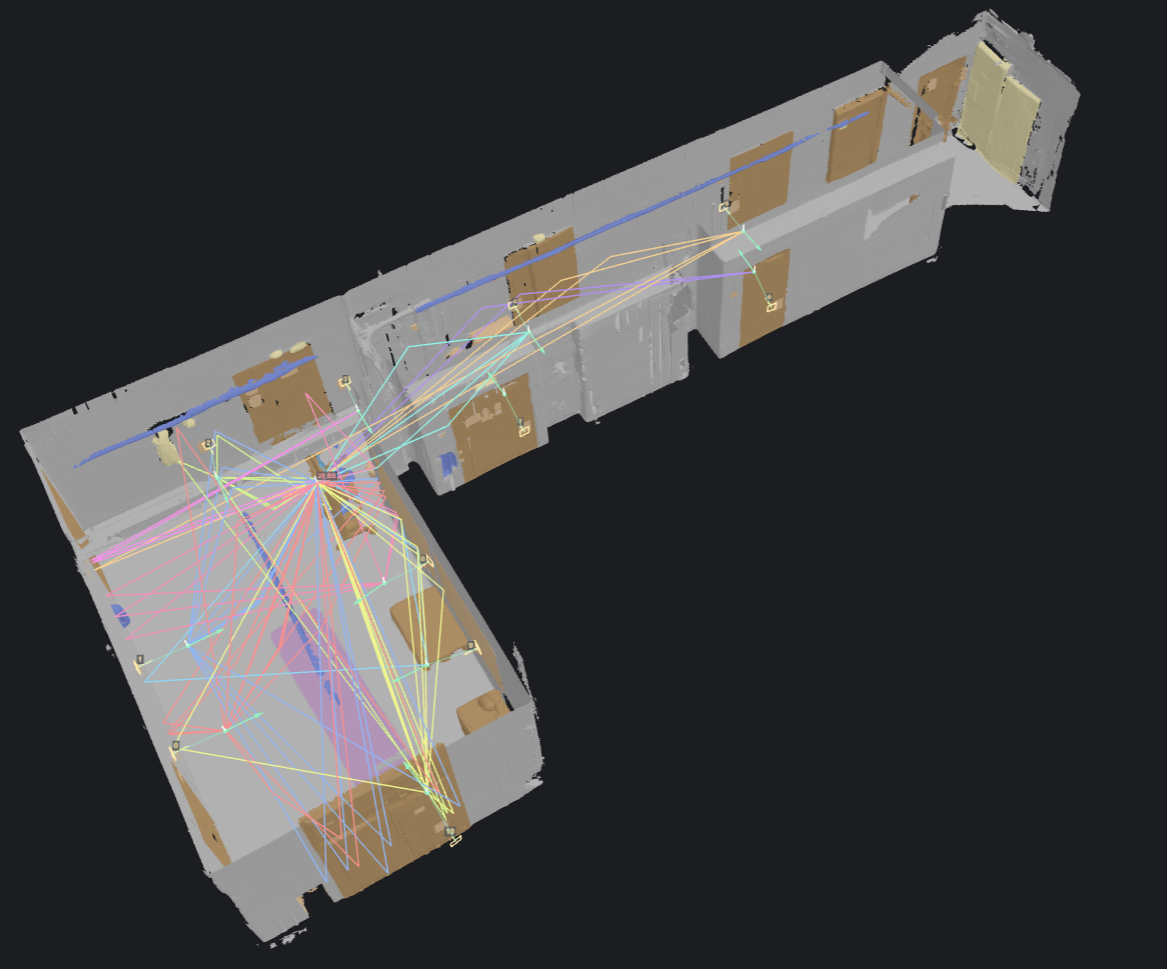} &
\includegraphics[width=0.3737\twinrow]{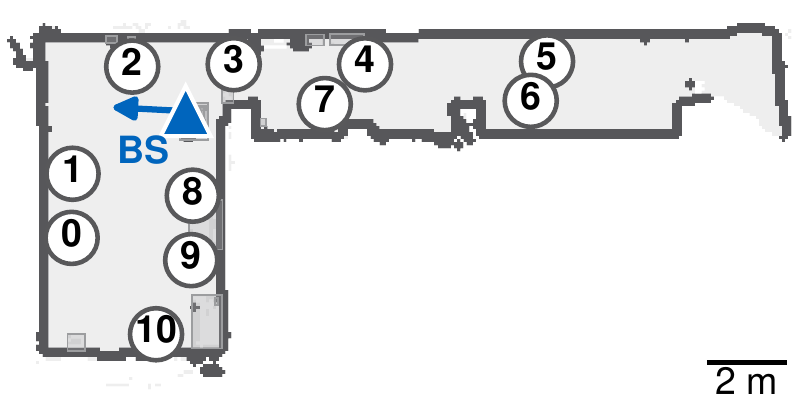} \\
\footnotesize\bfseries (a) 3D Reconstruction & \footnotesize\bfseries (b) Instances, Classes &
\footnotesize\bfseries (c) Materials, Rays & \footnotesize\bfseries (d) Floor Plan, Markers
\end{tabular}
\caption{The wireless-native twin of the corridor, built from a smartphone scan, with the BS and the 11 markers in (d).}
\label{fig:twin}
\end{figure*}

We built the agentic BS end to end, namely a wireless-native twin of our site, the tool and skill layers with a local
language model, and an FR3 testbed against which the twin is checked.

\subsection{The Wireless-Native Twin}
We scanned the corridor of the ACES Lab with a consumer-grade iPhone and reconstructed it with
the pipeline of~\cite{andrei2025multimodal} (Fig.~\ref{fig:twin}a to c), which yields the geometry, automatically
segmented into 90 object instances with their classes.
Each instance takes the material of its class from ITU-R~P.2040~\cite{itup2040}.
Unlike in~\cite{andrei2025multimodal}, where these labels lived on the point cloud, we transfer them to the mesh of
the ray tracer, so that every traced path names the objects it met.
Sionna RT~\cite{hoydis2024sionnart} traces the line of sight and specular reflections of up to two bounces at 9\,GHz,
with a 3GPP TR~38.901 antenna pattern~\cite{3gpp38901} in place of the unmeasured antennas.

The twin simulates not only the channel but the link itself, following~\cite{andrei2025multimodal}, so that twin and
testbed report the same quantities.
The transmitted 5G burst passes through the traced channel and thermal noise and is decoded by the same receiver code
as the
measured samples.
The only calibrated quantity is an effective transmit power $P_\mathrm{eff}$, which holds every gain and loss the
trace does not
model.
We fit it at a distance of 1\,m (Fig.~\ref{fig:testbed}).

\subsection{Plain-Text Skills over Standardized Tools}
\begin{figure}[!t]
\centering
\begin{tikzpicture}[
    x=\columnwidth, y=1cm, fig,
    band/.style={rounded corners=2.5pt, line width=0.7pt, minimum width=0.655\columnwidth,
                 anchor=north west, inner sep=3pt},
    head/.style={figtitle, anchor=north west, inner sep=3pt},
    chip/.style={draw=#1, fill=white, text=#1, line width=0.7pt, rounded corners=2pt,
                 figtitle, inner sep=2.5pt, minimum width=0.17\columnwidth},
    note/.style={fig, anchor=west, align=left},
  ]
  \node[band, draw=TUMDarkGray, fill=TUMLightGray!35, minimum height=0.55cm, align=center] (ag)
    at (0,0) {\textbf{Agent:} Local LLM};
  \node[band, draw=compC, fill=compC!8, minimum height=0.95cm] (sk) at (0,-0.77) {};
  \node[head, text=compC] at (sk.north west) {Skills (Composable)};
  \node[chip=skPredict]   at ($(sk.south)+(-0.2,0.33)$) {Predict};
  \node[chip=skReconcile] at ($(sk.south)+(0,0.33)$)    {Reconcile};
  \node[chip=skDirect]    at ($(sk.south)+(0.2,0.33)$)  {Direct};
  \node[band, draw=TUMDarkGray, fill=white, minimum height=0.8cm] (tl) at (0,-1.94) {};
  \node[head] at (tl.north west) {Tools (Standardized)};
  \node[font=\fontsize{5.6}{7}\selectfont\ttfamily] at ($(tl.south)+(0,0.24)$) {simulate\_link\ \ compare\_with\_measurements\ \ \dots};
  \node[band, draw=stdC, fill=stdC!8, minimum height=0.8cm] (ph) at (0,-2.96) {};
  \node[head, text=stdC] at (ph.north west) {Physics (Standardized)};
  \node[fig] at ($(ph.south)+(0,0.24)$) {Twin \quad Ray Tracer \quad 6G FR3 Link \quad Radios};
  \foreach \a/\b in {ag/sk, sk/tl, tl/ph} \draw[figarrow, TUMDarkGray] (\a.south) -- (\b.north);
  \node[note] at ($(sk.east)+(0.015,0)$) {\textbf{Markdown Files}\\Edited, Not Retrained};
  \node[note] at ($(tl.east)+(0.015,0)$) {\textbf{The Agent Sees Tools}\\Never Physics};
  \node[note] at ($(ph.east)+(0.015,0)$) {\textbf{Hardware Swap}\\Is a Config Change};
\end{tikzpicture}
\caption{Plain-text skills over standardized tools.}
\label{fig:stack}
\end{figure}
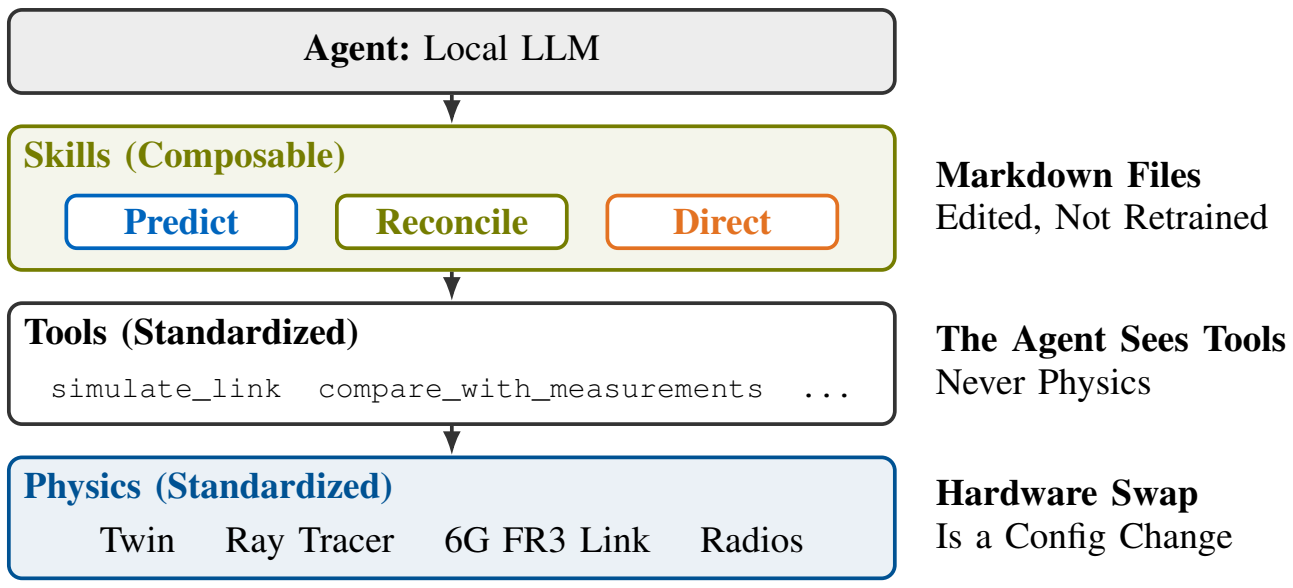

We implement the split of Fig.~\ref{fig:standardization} as two layers of one code base
(Fig.~\ref{fig:stack}), built the way agents are built today, namely as tools that a model can call and skills that
tell it in plain text how to use them~\cite{anthropic2025agents}.
A \emph{tool} is a function with a declared name, arguments, and return values.
The tools wrap the physics, namely the twin, the ray tracer, the FR3 link, and the radios, and hold every safety
gate, such as computational budgets, refusals, and withheld capabilities.
Two tools read the twin, where \texttt{describe\_twin} returns the scene with its objects, materials, and candidate
positions, and \texttt{simulate\_link} the EVM and BER predicted at a position, with the objects on its strongest paths.
Two tools read reality, where \texttt{read\_measurements} returns the same quantities as measured by the radio, and
\texttt{compare\_with\_measurements} the gap between twin and measurement at every marker.
Three tools plan, where \texttt{query\_link\_map} returns the path gain predicted over the floor,
\texttt{evaluate\_route} scores a route against it, and \texttt{plan\_route} computes a route with an exact planner.
The two tools that change the world are gated, since \texttt{commit\_material\_edit}, which corrects the twin, is
withheld, and \texttt{drive\_ue}, which moves a user, performs a dry run unless a human enables it.
A \emph{skill} is a Markdown file with a description of when to use it, a method, and the boundaries the agent must
keep.
Nothing in the skill layer executes, as an automated test enforces, so that the layers' interface is exactly the
set of tool definitions, which we propose to standardize.

\Predict's skill tells the agent to read the twin first, to shortlist candidates from the geometry, to spend its
simulations where the answer is least obvious, and to report every number as a prediction, never as a measurement.
\Reconcile's skill tells it to compare the twin with the measurement at every marker, to tie each gap to an object
through the paths of \texttt{simulate\_link}, and to answer with up to five ranked hypotheses, each with a
cause, an object or a value, and a probability.
\Direct's skill follows the chain of \textsc{SCoTT}~\cite{djuhera2025scott}, but through tools instead of images.
The orchestrator loads one skill, hands the model its instructions and tools only, and loops until the agent answers.
The model is Qwen3.6-27B~\cite{qwen3}, run on site so that neither the twin nor the measurements leave it.

\subsection{The FR3 Testbed}
\begin{figure}[!t]
\centering
\input{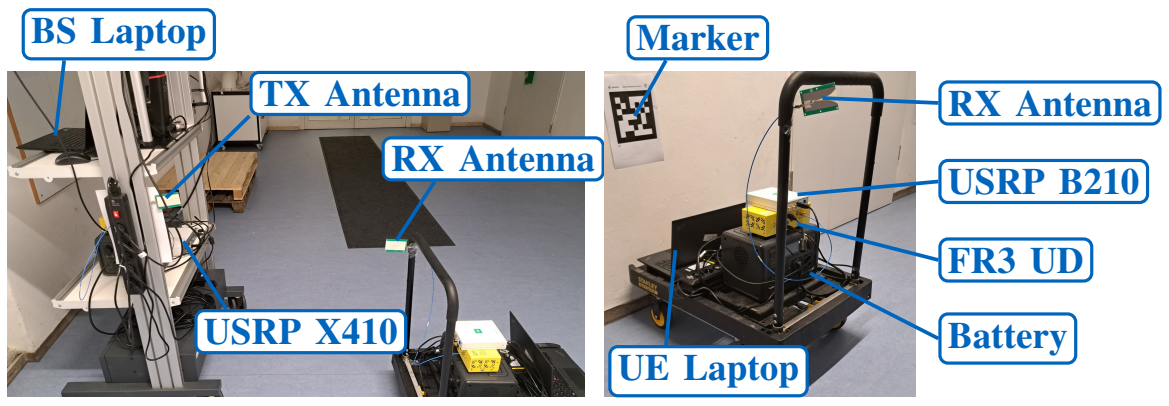}
\caption{The 9\,GHz FR3 testbed, with the BS and the UE cart in the corridor (left) and the cart at a marker (right).}
\label{fig:testbed}
\end{figure}

The testbed plays the role of reality and provides the measured link at known positions, against which the
twin and the agent are scored (Fig.~\ref{fig:testbed}).
The BS is an NI USRP~X410 with a Pi-Radio FR3 Up/Down Converter (UD) to 9\,GHz and a Vivaldi TX antenna, and
streams a 5G NR downlink burst from our open 5G stack.
The User Equipment (UE) is a USRP~B210 with the matching UD and a Vivaldi RX antenna, on a cart moved through the
corridor.
Since a comparison with the twin requires the UE position in the twin's coordinates, we placed 11 ArUco markers on the
walls at antenna height, which the scan detects and places in the twin
(Fig.~\ref{fig:twin}d), so that a measurement and a simulation at the same marker refer to the same position without
external
positioning.
The two ends share no clock, so every comparison uses quantities invariant to an unknown delay and phase,
namely the EVM, the BER, and the receiver's frequency offset, over at least 150 decoded frames per marker.

\section{Evaluation}

The evaluation follows the chain from the twin to an action in the real world, and each of its four questions
asks for what the next one relies on.
An agent that reasons over a twin is only as good as that twin, so we first ask whether the twin reproduces the
measured link.
\Predict{} pays off only if the agent reads the twin more efficiently than an exhaustive simulation, so we ask whether
it finds the best link under a simulation budget.
A twin drifts from reality as objects move, materials are mislabeled, and hardware changes, so we ask whether
\Reconcile{} notices such a fault and names its cause.
Finally, \Direct{} acts on the twin, so we ask whether its decisions hold in reality when the twin is wrong.
The first two questions are answered against measurements from the testbed.
The last two require a fault that is known exactly, so we inject it, where a second copy of the twin plays the
ground truth and the twin handed to the agent differs from it by a fault the agent is not told about.
Throughout, we measure the error of the twin at a marker by
\begin{equation}
  \varepsilon = 20\log_{10}\left(\mathrm{EVM}_\mathrm{meas}/\mathrm{EVM}_\mathrm{twin}\right)
  \label{eq:error}
\end{equation}
in dB, which is positive where the twin predicts a better link than is measured.

\subsection{The Twin Against the Measurement}
\label{sec:twinmeas}
\begin{figure}[!t]
\centering
\newcommand{\markerrow}[7]{%
  \draw[figgray, line width=0.5pt] ([xshift=-2.2pt]axis cs:#1,#2) -- ([xshift=2.2pt]axis cs:#1,#5);
  \draw[TUMBlue, line width=0.9pt] ([xshift=-2.2pt]axis cs:#1,#3) -- ([xshift=-2.2pt]axis cs:#1,#4);
  \draw[figdark, line width=0.9pt] ([xshift=2.2pt]axis cs:#1,#6) -- ([xshift=2.2pt]axis cs:#1,#7);
  \node[circle, fill=TUMBlue, draw=white, line width=0.3pt, inner sep=1.3pt]
    at ([xshift=-2.2pt]axis cs:#1,#2) {};
  \node[rectangle, fill=figdark, draw=white, line width=0.3pt, inner sep=1.5pt]
    at ([xshift=2.2pt]axis cs:#1,#5) {};
}
\begin{tikzpicture}
\begin{semilogyaxis}[
  paperaxis,
  width=0.87\columnwidth, height=1.9cm,
  xmin=-0.6, xmax=10.6, ymin=2, ymax=140,
  xtick={0,1,...,10},
  ytick={3,10,30,100}, yticklabels={3,10,30,100}, yminorticks=false,
  xlabel={Marker}, ylabel={EVM (\%)},
  ymajorgrids,
  axis x line*=bottom, axis y line*=left,
]
  \fill[figlight, opacity=0.55] (axis cs:-0.6,90) rectangle (axis cs:10.6,140);
  \node[figmuted, anchor=east, inner sep=1pt] at (axis cs:10.5,112) {No usable link};
  \input{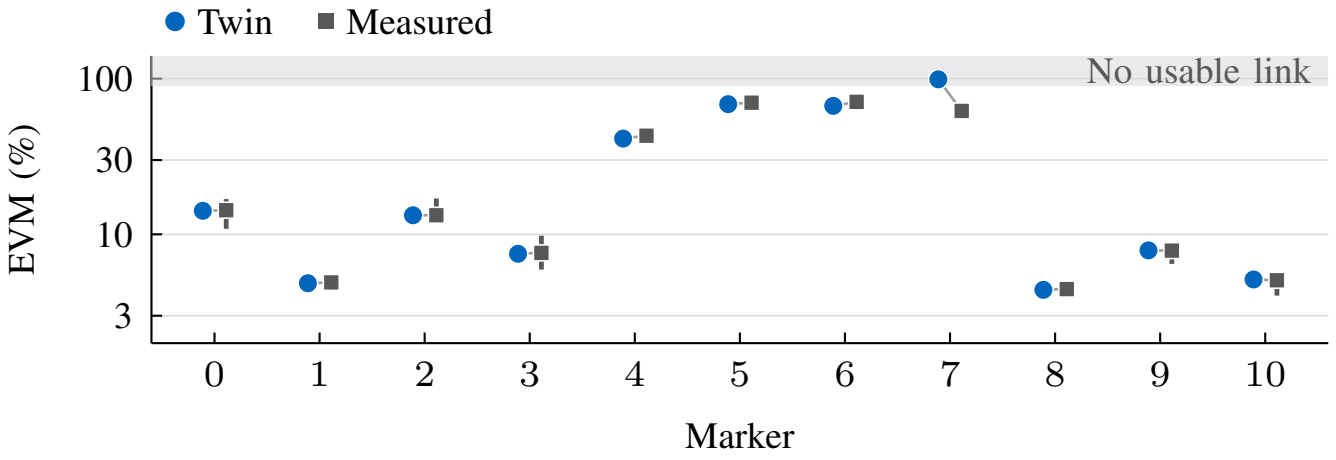}
  \node[circle, fill=TUMBlue, inner sep=1.3pt] (kt) at (rel axis cs:0.02,1.12) {};
  \node[fig, anchor=west, inner sep=2pt] (ktl) at (kt.east) {Twin};
  \node[rectangle, fill=figdark, inner sep=1.5pt, anchor=west] (km) at ([xshift=6pt]ktl.east) {};
  \node[fig, anchor=west, inner sep=2pt] at (km.east) {Measured};
\end{semilogyaxis}
\end{tikzpicture}
\caption{Median EVM of the twin and of the measurement at the 11 markers, with the measurement's interdecile range.}
\label{fig:twinmeas}
\end{figure}

A twin built from a smartphone scan and tabulated material properties reproduces the link that a 5G receiver measures
at 9\,GHz (Fig.~\ref{fig:twinmeas}).
The error stays within $|\varepsilon| \leq 0.5$\,dB at all ten markers
that the ray tracer reaches, and this agreement holds over the whole range of link qualities, from an EVM of 4\,\% to
70\,\%.
The exception is marker~7, the only one without line of sight, where the receiver still decodes while the twin finds
no line-of-sight or specular path.

\subsection{\Predict: Finding the Best Link with Few Simulations}
\begin{figure}[!t]
\centering
\input{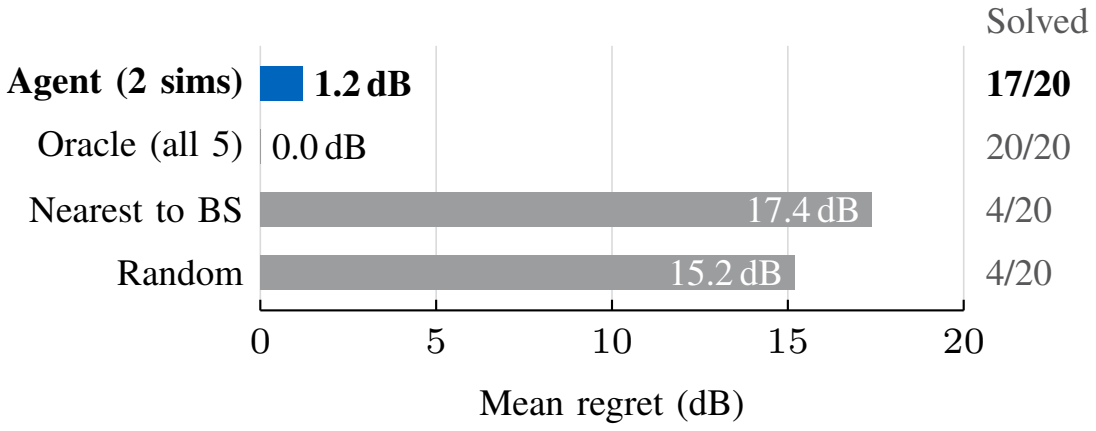}
\caption{\Predict{} over 20 episodes, with the mean regret against the twin and the episodes solved.}
\label{fig:predict}
\end{figure}

The agent finds the best link with less than half of the simulations, because it reasons about the scene before it
simulates.
In each of 20 episodes, it is given five candidate markers and has to name the one with the lowest EVM.
It may read the description of the twin freely but simulate only two of the five links.
We score a choice by its regret $\rho$, which is the ratio in~\eqref{eq:error} taken between the EVM of the chosen
marker and that of the best one, and we count an episode as solved if the choice is statistically as good as the best,
that is, if its median EVM lies within the interdecile range of the best marker's EVM.
The references are an oracle that simulates all five links, the marker nearest to the BS, and a random choice.

Scored on the twin, the agent solves 17 of 20 episodes at a mean regret of 1.2\,dB, where the nearest marker and the
random choice solve four each (Fig.~\ref{fig:predict}).
For example, it reads from the scene that ``markers 3 and 7 are significantly behind the antenna boresight'',
discards them, and spends its two simulations on the remaining contenders.
Scored on the measurement, the mean regret of the agent is 2.8\,dB, within 0.5\,dB of that of the oracle, which places
the remaining regret in the twin and not in the agent.

\subsection{\Reconcile: Diagnosing a Faulty Twin}
\begin{figure}[!t]
\centering
\input{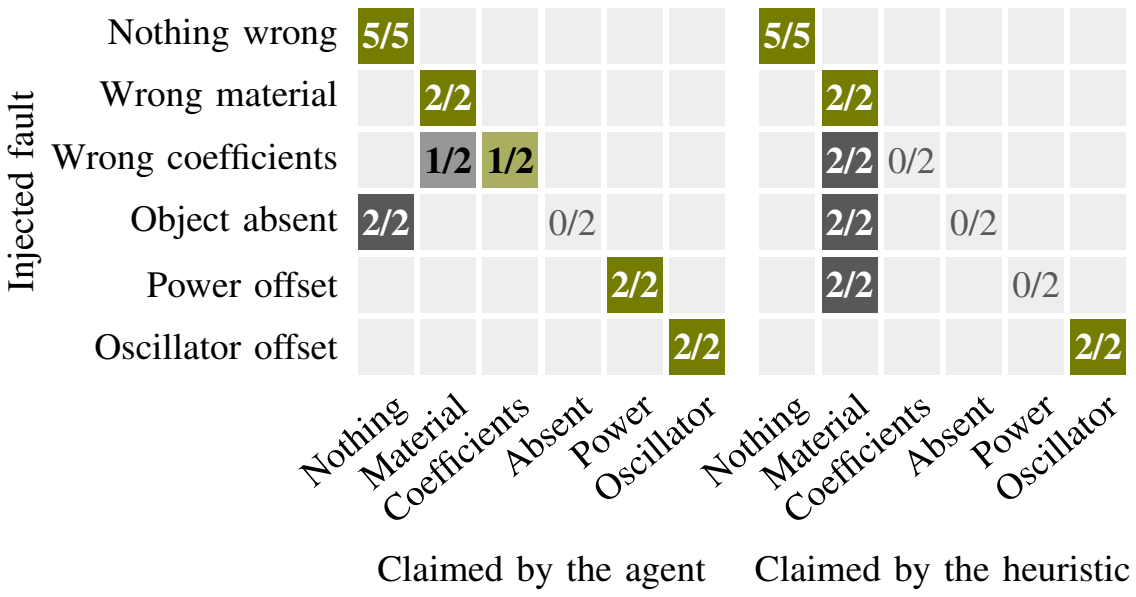}
\caption{Injected fault against the cause named by the agent (left) and by the rule-based baseline (right) in 15
episodes.}
\label{fig:reconcile}
\end{figure}

\begin{figure}[!t]
\centering
\input{figures/data/direct_values}
\begin{tikzpicture}[
  maplabel/.style={figtitle, inner sep=0.6pt, fill=white, fill opacity=0.75, text opacity=1,
                   rounded corners=1pt},
]
\begin{axis}[
  name=map, at={(0,0)}, anchor=south west,
  width=0.75\columnwidth, scale only axis, axis equal image,
  xmin=\DirectXmin, xmax=\DirectXmax, ymin=\DirectYmin, ymax=\DirectYmax,
  hide axis, clip=false,
]
  \addplot graphics[xmin=\DirectXmin, xmax=\DirectXmax, ymin=\DirectYmin, ymax=\DirectYmax]
    {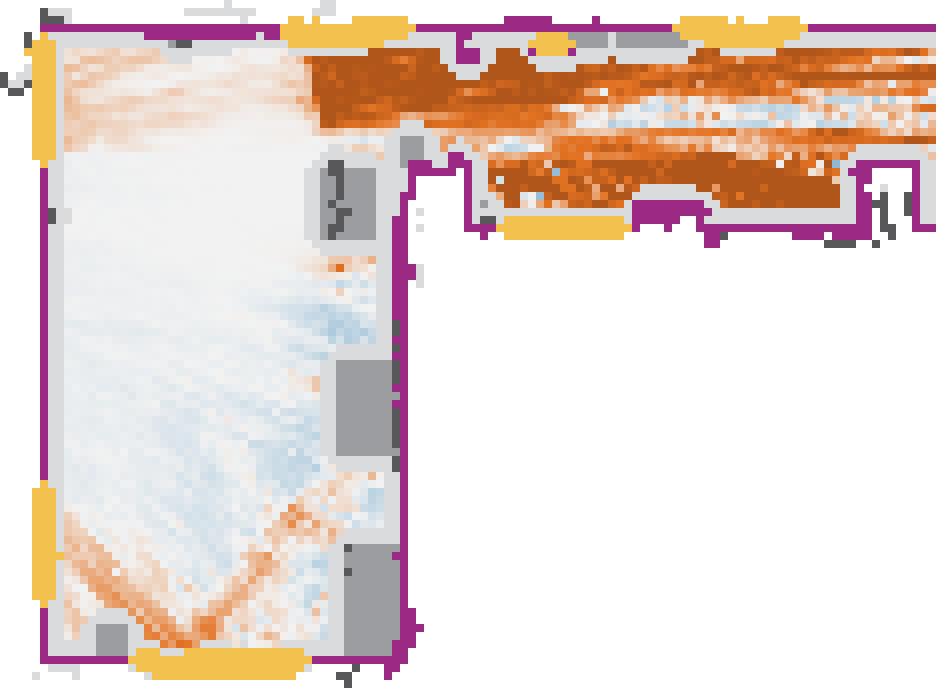};
  \addplot[white, line width=2.4pt, line cap=round] table {figures/data/direct_route_agent.dat};
  \addplot[black, line width=1.1pt, line cap=round] table {figures/data/direct_route_agent.dat};
  \addplot[white, line width=2.4pt, line cap=round] table {figures/data/direct_route_oracle.dat};
  \addplot[dirOracle, line width=1.1pt, dash pattern=on 3pt off 1.3pt]
    table {figures/data/direct_route_oracle.dat};
  \node[regular polygon, regular polygon sides=3, fill=TUMBlue, draw=white, line width=0.4pt,
        inner sep=1.2pt] at (axis cs:\DirectBSX,\DirectBSY) {};
  \node[maplabel, text=TUMBlue, anchor=\DirectBSAnchor, xshift=\DirectBSShiftX,
        yshift=\DirectBSShiftY] at (axis cs:\DirectBSX,\DirectBSY) {BS};
  \node[circle, fill=white, draw=black, line width=0.6pt, inner sep=1.2pt]
    at (axis cs:\DirectStartX,\DirectStartY) {};
  \node[maplabel, anchor=\DirectStartAnchor, xshift=\DirectStartShiftX, yshift=\DirectStartShiftY]
    at (axis cs:\DirectStartX,\DirectStartY) {Start};
  \node[circle, fill=white, draw=black, line width=0.6pt, inner sep=1.2pt]
    at (axis cs:\DirectGoalX,\DirectGoalY) {};
  \node[maplabel, anchor=\DirectGoalAnchor, xshift=\DirectGoalShiftX, yshift=\DirectGoalShiftY]
    at (axis cs:\DirectGoalX,\DirectGoalY) {Goal};
  \draw[line width=0.7pt] (rel axis cs:0.985,0.03) -- ++(axis direction cs:-2,0)
    node[fig, midway, above, inner sep=1.5pt] {2\,m};
  \coordinate (key) at (rel axis cs:0.53,0.56);
\end{axis}
\node[figtitle, anchor=north west, inner sep=0pt] (ct) at (key) {Path-Gain Error $\bm{\delta}$ (dB)};
\begin{scope}[shift={([yshift=-4pt]ct.south west)}, x=0.085\columnwidth, y=1pt]
  \foreach \i/\ca/\cb in {0/errA/errB, 1/errB/errC, 2/errC/errD, 3/errD/errE}
    \shade[left color=\ca, right color=\cb] (\i,0) rectangle (\i+1,-5);
  \draw[line width=0.3pt] (0,0) rectangle (4,-5);
  \foreach \x/\t in {0/{$-$15}, 2/0, 4/15} {
    \draw[line width=0.3pt] (\x,-5) -- (\x,-6.5);
    \node[fig, anchor=north, inner sep=2.5pt] at (\x,-5) {\t};
  }
  \coordinate (cb) at (0,-17);
\end{scope}
\draw[black, line width=1.1pt] ([yshift=-9pt]cb) -- ++(12pt,0) coordinate (a);
\node[fig, anchor=west, inner sep=2pt] (al) at (a) {Agent};
\draw[dirOracle, line width=1.1pt, dash pattern=on 3pt off 1.3pt]
  ([xshift=8pt]al.east) -- ++(12pt,0) coordinate (o);
\node[fig, anchor=base west, inner sep=2pt] at (o |- al.base) {Oracle};
\node[fig, anchor=north west, inner sep=0pt] (w) at ([yshift=-18pt]cb)
  {\tikz\fill[dirWall] (0,0) rectangle (5pt,5pt);~Mislabeled Walls};
\node[fig, anchor=north west, inner sep=0pt] at ([yshift=-4pt]w.south west)
  {\tikz\fill[dirDoor] (0,0) rectangle (5pt,5pt);~Mislabeled Doors};
\end{tikzpicture}
\caption{Path-gain error $\delta$ of a twin with the wrong wall and door materials, with two routes that both meet $G$
on the twin.}
\label{fig:direct}
\end{figure}

The agent explains a disagreement between twin and reality in physical terms.
From link measurements at 11 markers alone, it tells a mislabeled wall from a hardware offset, names the object and
its correct material, and raises no false alarm.
It fails where a fault's effect lies below the measurement noise.

We test the diagnose half of \Reconcile, since the commit half is withheld.
The agent reads the ground truth at the 11 markers through its tools and has to state whether its twin is wrong,
where, and why.
We inject five faults in the scene and in the hardware, each in two episodes next to five episodes without a fault,
namely a wrong material label (concrete walls labeled plasterboard and wooden doors metal), wrong material
coefficients (the permittivity of the dominant wall halved), a missing shelf, a power offset of 6\,dB, and an
oscillator offset of $-5.8$\,kHz, the median measured on the testbed.
The rule-based baseline maps a frequency-offset error of constant sign to the oscillator offset, a uniform
$\varepsilon$ to the power offset, and anything else to a wrong material on the strongest path.

The agent names the correct cause in 12 of 15 episodes and the baseline in 9, both without a false alarm
(Fig.~\ref{fig:reconcile}).
For the wrong label, it names the wall and its true material, and for the halved permittivity it concludes in
one of two episodes that ``the concrete material coefficients in the twin overestimate reflection loss'', while it
takes the other for a wrong label.
It estimates the power offset as 6.5\,dB and the oscillator offset within 150\,Hz.
The baseline misses the power offset.
Neither finds the missing shelf, which changes the link by about 1\,dB at one marker, where the agent reports no
fault and the baseline a wrong material, as for every fault but the oscillator offset.

\subsection{\Direct: Wireless-Aware Routes on a Faulty Twin}
\begin{table}[!t]
\centering
\def\DirectXmin{-9.64}
\def\DirectXmax{2.06}
\def\DirectYmin{-4.57}
\def\DirectYmax{4.03}
\def\DirectBSX{-5.52}
\def\DirectBSY{1.76}
\def\DirectBSShiftX{4.0pt}
\def\DirectBSShiftY{-0.2pt}
\def\DirectBSAnchor{west}
\def\DirectStartX{1.00}
\def\DirectStartY{3.00}
\def\DirectStartShiftX{3.9pt}
\def\DirectStartShiftY{1.1pt}
\def\DirectStartAnchor{west}
\def\DirectGoalX{-8.60}
\def\DirectGoalY{-3.50}
\def\DirectGoalShiftX{-2.1pt}
\def\DirectGoalShiftY{-3.4pt}
\def\DirectGoalAnchor{north east}
\def\DirectG{-64.7}
\def\DirectAgentRoom{-69.1}
\def\DirectAgentVerdict{misses}
\def\DirectOracleRoom{-64.5}
\def\DirectOracleVerdict{meets}
\def\DirectWallKey{Wall: twin plasterboard, room concrete}
\def\DirectDoorKey{Doors: twin metal, room wood}
\def\DirectEpisodes{70}
\def\DirectOptimisticEpisodes{30}
\def\DirectOtherEpisodes{40}

\expandafter\def\csname dirname4\endcsname{DP-WA$^*$~\cite{djuhera2025scott}}
\expandafter\def\csname dirname3\endcsname{Agent, \textsc{SCoTT}}
\expandafter\def\csname dirname2\endcsname{Agent, \textsc{SCoTT} with DP-WA$^*$}
\expandafter\def\csname dirname1\endcsname{Agent, \Reconcile{} first}
\expandafter\def\csname dirname0\endcsname{DP-WA$^*$, upper bound}
\expandafter\def\csname dirmap4\endcsname{Twin}
\expandafter\def\csname dirmap3\endcsname{Twin}
\expandafter\def\csname dirmap2\endcsname{Twin}
\expandafter\def\csname dirmap1\endcsname{Twin}
\expandafter\def\csname dirmap0\endcsname{Ground truth}
\newcommand{\directrow}[8]{\csname dirname#1\endcsname & \csname dirmap#1\endcsname & #3 of #4 & #6 of #7 \\}
\caption{Routes that meet $G$ on the ground truth, where the twin overestimates the path gain ($\delta > 0$) and
otherwise.}
\label{tab:direct}
\footnotesize
\setlength{\tabcolsep}{4pt}
\makeatletter
\begin{tabular}{@{}llcc@{}}
\toprule
 & & \multicolumn{2}{c}{Meets $G$ on Ground Truth} \\
\cmidrule(l){3-4}
Planner & Plans on & $\delta > 0$ & Otherwise \\
\midrule
\directrow{4}{DP-WA$^*$}{5}{30}{16.7}{40}{40}{100.0}
\directrow{3}{SCoTT agent}{5}{30}{16.7}{32}{40}{80.0}
\directrow{2}{SCoTT-DP agent}{6}{30}{20.0}{40}{40}{100.0}
\directrow{1}{Reconcile first}{7}{30}{23.3}{40}{40}{100.0}
\directrow{0}{Oracle}{30}{30}{100.0}{40}{40}{100.0}

\bottomrule
\end{tabular}
\makeatother

\end{table}

\Direct{} turns the twin into an action, and an action is as good as the twin it was planned on.
We therefore plan routes on a twin that may be wrong, evaluate them on the correct one, and ask how much a wrong twin
costs and whether \Reconcile{} recovers the loss.
The agent plans as well as an optimal planner, a twin that overestimates the path gain breaks the routes of both, and
a diagnosis alone does not yet recover them.

The task is the wireless-aware navigation of \textsc{SCoTT}~\cite{djuhera2025scott}, which guides a user or a
robot from a start to a goal along the shortest route whose mean path gain stays at or above a threshold $G$.
We use its two planners.
DP-WA$^*$ extends the A$^*$ search by dynamic programming and finds the optimal route by an exhaustive search.
\textsc{SCoTT} replaces this search by a chain of three steps for a language model, namely a coarse route, focus
areas around it, and a refined route inside them, and can also restrict DP-WA$^*$ to the focus areas.
Our agent queries the twin's ray-traced radio map through its tools, on a 0.1\,m grid.

The agent plans on seven twins, namely the correct one and six with a fault (two with wrong material labels,
two with a wrong wall permittivity, and two with changed geometry), for ten pairs of start and goal each, that is,
in 70 episodes.
What decides the outcome is the sign of the twin's path-gain error $\delta = g_\mathrm{twin} - g_\mathrm{gt}$ in dB,
the difference of the path gains of the twin and of the ground truth at a position.
For $\delta > 0$ the twin overestimates the path gain, so that a route can meet $G$ on the twin and miss it in
reality.
This is the case along the whole corridor for both wrong labels, with $\delta$ of 10 to 15\,dB, and for the doubled
wall permittivity, with 3 to 5\,dB, that is, in 30 episodes.
In the other 40, the twin is correct, underestimates the path gain, or deviates only locally.
Of the five planners in Table~\ref{tab:direct}, DP-WA$^*$ and three variants of the agent plan on the twin, and
DP-WA$^*$ on the ground truth gives the upper bound.

On the twin, the agent with DP-WA$^*$ in its focus areas meets $G$ in all 70 episodes, with routes within 2\,\% of the
optimal length, so that planning through tools matches the optimal planner.
On the ground truth (Table~\ref{tab:direct}), where the twin does not overestimate the path gain, all 40 routes
still meet $G$, and an underestimate only costs length, about 10\,\% over the oracle's route.
Where it overestimates, only 6 of 30 routes meet $G$, and DP-WA$^*$ on the same twin fares no better.
In Fig.~\ref{fig:direct}, the agent's route through the corridor reaches a mean path gain of
$\DirectAgentRoom$\,dB on the ground truth and misses
$G = \DirectG$\,dB by 4.4\,dB, whereas the oracle's route meets it with $\DirectOracleRoom$\,dB.

Running \Reconcile{} before \Direct{} does not yet recover these routes, with 7 of 30 against 6.
The agent diagnosed a fault and previewed a corrected map in 12 of the 30 episodes, but it planned on the uncorrected
twin in all of them, because the markers near its route agreed with the twin, while $\delta$ was large along the
corridor, where the markers are close to the noise floor.
The two skills therefore have to be chained more tightly, in that a diagnosis is written back into the twin and the
measurements cover the region in which the agent acts.

\section{Frontiers and Call to Action}
We have shown that the agentic BS is possible today, not only in simulation but on real hardware in FR3.
A local language model reads a twin built from a smartphone scan, finds the best link with few simulations,
explains why the twin disagrees with a measurement, and plans routes as well as an optimal planner.
The limit lies in the twin and not in the agent, and three challenges follow.
First, the twin has to stay correct while its environment changes.
Our agent diagnoses a faulty twin but does not repair it, and a safe automatic update requires the
reconstruction of dynamic scenes, an open problem.
Second, a twin can only be checked where measurements exist.
A few control points do not cover the region where the agent acts, whereas ISAC can provide measurements over the whole
site~\cite{keskin2025isac}.
Third, our experiments on \Direct{} end in simulation, and the next step is to task real users and robots over the
air.

The larger task is not ours alone.
We ask the community to standardize the tool interfaces and the guarantees of security, privacy, and resilience,
and to leave the use cases to skills.
New capabilities then ship as skills instead of releases, every year instead of every ten, and they can address
technical, economic, and societal problems that a frozen standard cannot anticipate.

\printbibliography

@article{andrei2024dtplatform,
  author  = {Andrei, Vlad C. and Li, Xinyang and Fees, Filip and Feik, Andreas and M\"onich, Ullrich J. and Boche, Holger},
  title   = {A Digital Twinning Platform for Integrated Sensing, Communications and Robotics},
  journal = {IEEE Journal on Communications and Sensing (JC\&S)},
  year    = {2024}
}

@inproceedings{andrei2025multimodal,
  author    = {Andrei, Vlad C. and Djuhera, Aladin and Li, Xinyang and M\"a\"att\"a, Markus and Mustaniemi, Janne and Vaara, Juha and Susarla, Praneeth and M\"onich, Ullrich J. and Bordallo L{\'o}pez, Miguel and Boche, Holger and Alkhateeb, Ahmed},
  title     = {Digital Twinning of Integrated Sensing and Communications Systems from Multimodal Data: An Experimental Perspective},
  booktitle = {Proc. Asilomar Conf. Signals, Syst., Comput.},
  year      = {2025}
}

@inproceedings{djuhera2025scott,
  author    = {Djuhera, Aladin and Seffo, Amin and Andrei, Vlad C. and Boche, Holger and Saad, Walid},
  title     = {{SCoTT}: Strategic Chain-of-Thought Tasking for Wireless-Aware Robot Navigation in Digital Twins},
  booktitle = {Proc. Asilomar Conf. Signals, Syst., Comput.},
  year      = {2025}
}

@misc{gsma2021mmwave,
  author       = {{GSMA Intelligence}},
  title        = {The Economics of {mmWave} {5G}},
  howpublished = {GSMA Intelligence Research Report},
  year         = {2021}
}

@inproceedings{urllc2024hotnets,
  author    = {Maghsoudnia, Arman and Vlad, Eduard and Gong, Aoyu and Dumitriu, Dan Mihai and Hassanieh, Haitham},
  title     = {Ultra-Reliable Low-Latency in {5G}: A Close Reality or a Distant Goal?},
  booktitle = {Proc. ACM Workshop on Hot Topics in Networks (HotNets)},
  year      = {2024}
}

@article{ji2023isactestbed,
  author  = {Ji, Kejia and Zhang, Qixun and Wei, Zhiqing and Feng, Zhiyong and Zhang, Ping},
  title   = {Networking Based {ISAC} Hardware Testbed and Performance Evaluation},
  journal = {IEEE Communications Magazine},
  volume  = {61},
  pages   = {76--82},
  year    = {2023}
}

@article{alkhateeb2023rtdt,
  author  = {Alkhateeb, Ahmed and Jiang, Shuaifeng and Charan, Gouranga},
  title   = {Real-Time Digital Twins: Vision and Research Directions for {6G} and Beyond},
  journal = {IEEE Communications Magazine},
  year    = {2023}
}

@inproceedings{hoydis2024sionnart,
  author    = {Hoydis, Jakob and Aoudia, Fay\c{c}al Ait and Cammerer, Sebastian and Euchner, Florian and Nimier-David, Merlin and Ten Brink, Stephan and Keller, Alexander},
  title     = {{Sionna RT}: Differentiable Ray Tracing for Radio Propagation Modeling},
  booktitle = {Proc. IEEE Int. Conf. Commun. (ICC) Workshops},
  year      = {2024}
}

@misc{sitebeam2025,
  author       = {Jiang, Shuaifeng and Charan, Gouranga and Alkhateeb, Ahmed},
  title        = {Digital Twin Aided Millimeter Wave {MIMO}: Site-Specific Beam Codebook Learning},
  howpublished = {arXiv:2512.01902},
  year         = {2025}
}

@misc{agentran2025,
  author       = {Polese, Michele and Bonati, Leonardo and D'Oro, Salvatore and Melodia, Tommaso},
  title        = {{AgentRAN}: An Agentic {AI} Architecture for Autonomous Control of Open {6G} Networks},
  howpublished = {arXiv:2508.17778},
  year         = {2025}
}

@article{agoran2025,
  author  = {Chatzistefanidis, Ilias and Nikaein, Navid and Leone, Andrea and Maatouk, Ali and Tassiulas, Leandros and Morabito, Roberto and Pitsiorlas, Ioannis and Kountouris, Marios},
  title   = {{Agoran}: An Agentic Open Marketplace for {6G RAN} Automation},
  journal = {Computer Networks},
  year    = {2025}
}

@article{keskin2025isac,
  author  = {Keskin, Musa Furkan and Mojahedian, Mohammad Mahdi and Lacruz, Jesus O. and Marcus, Carina and Eriksson, Olof and Giorgetti, Andrea and Widmer, Joerg and Wymeersch, Henk},
  title   = {Fundamental Trade-Offs in Monostatic {ISAC}: A Holistic Investigation Toward {6G}},
  journal = {IEEE Transactions on Wireless Communications},
  volume  = {24},
  number  = {9},
  pages   = {7856--7873},
  year    = {2025}
}

@inproceedings{zhan2024injecagent,
  author    = {Zhan, Qiusi and Liang, Zhixiang and Ying, Zifan and Kang, Daniel},
  title     = {{InjecAgent}: Benchmarking Indirect Prompt Injections in Tool-Integrated Large Language Model Agents},
  booktitle = {Findings of the Association for Computational Linguistics (ACL)},
  year      = {2024}
}

@misc{itup2040,
  author       = {{ITU-R}},
  title        = {Recommendation {ITU-R} {P}.2040: Effects of Building Materials and Structures on Radiowave
                  Propagation Above About 100 {MHz}},
  howpublished = {International Telecommunication Union},
}

@misc{3gpp38901,
  author       = {{3GPP}},
  title        = {Study on Channel Model for Frequencies from 0.5 to 100 {GHz}},
  howpublished = {3GPP TR 38.901},
}

@misc{qwen3,
  author       = {An Yang and others},
  title        = {Qwen3 Technical Report},
  howpublished = {arXiv:2505.09388},
  year         = {2025},
}

@inproceedings{djuhera2026monolithic,
  author    = {Aladin Djuhera and Farhan Ahmed and Vlad C. Andrei and Swanand Ravindra Kadhe and Alecio Binotto and
               Haris Gacanin and Holger Boche},
  title     = {Against the Monolithic Wireless World Model: Why {NextG} Needs Composable and Agentic Intelligence},
  booktitle = {ICML Workshop on AI and ML for NextG},
  year      = {2026},
  note      = {arXiv:2605.16689},
}

@misc{anthropic2025agents,
  author       = {{Anthropic}},
  title        = {Model Context Protocol and Agent Skills Specifications},
  howpublished = {modelcontextprotocol.io and agentskills.io},
  date         = {2024/2025},
}
\end{document}